\documentclass[aps,prl,reprint,floatfix,amsmath,amssymb,longbibliography]{revtex4-2}
\usepackage{graphicx}
\usepackage{bm}
\usepackage[colorlinks=true,allcolors=blue]{hyperref}
\hypersetup{
  pdftitle={Phase locking and long-range order in the one-dimensional
            Kuramoto model with hyperuniform frequencies},
  pdfauthor={Harukuni Ikeda}
}

\newcommand{\ii}{\mathrm{i}}
\newcommand{\EA}{\Delta_{\mathrm{EA}}}
\newcommand{\Kc}{K_{\mathrm{c}}}
\newcommand{\bq}{\bm{q}}
\newcommand{\bx}{\bm{x}}

\begin{document}

\title{Phase locking and long-range order in the one-dimensional\texorpdfstring{\\}{ }
Kuramoto model with hyperuniform frequencies}
\author{Harukuni Ikeda}
\affiliation{Yukawa Institute for Theoretical Physics, Kyoto University,
Kyoto 606-8502, Japan}
\date{\today}

\begin{abstract}
Hyperuniform natural frequencies can stabilize long-range phase order in
a one-dimensional Kuramoto chain with nearest-neighbor coupling. We
construct random $n$-site blocks whose frequency spectrum vanishes as
$q^{2(n-1)}$. Exact solutions and simulations show complete frequency
locking at finite coupling for $n\geq2$, yet phase order survives only
for odd $n$. For even $n\geq4$, nonlinear phase shifts accumulate
randomly, contrary to linear theory. For odd $n$, local reflection
symmetry cancels these shifts in each block, showing that symmetry, not
hyperuniformity alone, protects order.
\end{abstract}

\maketitle

\emph{Introduction}---Synchronization occurs in a wide range of
nonequilibrium systems, from biological and chemical oscillators to
engineered networks. The Kuramoto model describes how phase oscillators
with different natural frequencies synchronize~\cite{Kuramoto1984}. Its
simplicity and analytical tractability have made the model and its
variants central to the study of collective dynamics in many-body
systems~\cite{Strogatz2000,Acebrn2005,Strogatz2024}. In its original
form, all-to-all coupling allows a mean-field description.

Replacing all-to-all coupling with nearest-neighbor interactions on a
$d$-dimensional lattice reveals a distinction between two forms of
synchronization~\cite{Sakaguchi1987,Strogatz1988,Daido1988,Hong2005,Hong2007,Hong2008}.
Frequency entrainment occurs when a macroscopic fraction of the
oscillators share a common time-averaged frequency. Long-range phase
order requires phase coherence over arbitrarily large distances. Even
when all oscillators rotate together, small phase differences between
neighbors can accumulate and destroy this coherence. For independent,
identically distributed natural frequencies, analytical and numerical
studies indicate lower critical dimensions
$d_{\mathrm{l}}^{\mathrm{F}}=2$ for frequency entrainment and
$d_{\mathrm{l}}^{\mathrm{P}}=4$ for long-range phase
order~\cite{Sakaguchi1987,Daido1988,Hong2004,Hong2005,Hong2007}.

The conditions for synchronization can be altered by varying the
spectral dimension of the coupling network~\cite{Millan2019,Sarkar2024}
or the range of interactions~\cite{Rogers1996,Mate2002,Chowdhury2010}. A
complementary approach is to control the spatial correlations of the
natural frequencies while keeping the interaction geometry fixed. For
instance, negative correlations between neighboring frequencies can
facilitate synchronization~\cite{Brede2008,Brede2010}. Even in one
dimension, suitably rearranging randomly drawn frequencies can yield
complete frequency locking at finite
coupling~\cite{Wu2012,Dekker2013,Huang2014,Chen2019}. Experiments on
two-dimensional laser arrays have also shown that frequency correlations
strongly affect synchronization~\cite{Pando2024}. However, how such
correlations affect the two lower critical dimensions remains largely
unexplored.

Correlations that suppress long-wavelength fluctuations are particularly
promising for stabilizing order in low dimensions. A random field is
\emph{hyperuniform} if its spectral density vanishes as $q\to0$,
typically as $S(q)\sim q^\alpha$ with
$\alpha>0$~\cite{Torquato2003,Torquato2016,Torquato2018}. This
suppression can stabilize long-range order in two-dimensional
crystals~\cite{Galliano2023,Kuroda2025} and other one- and
two-dimensional nonequilibrium
systems~\cite{Ikeda2023,IkedaKuroda2024,Ikeda2024}. Hyperuniform
disorder can also modify critical behavior~\cite{Crowley2019} and is
predicted to reduce the lower critical dimension of zero-temperature
random-field models~\cite{Schwartz1993,Nattermann1997,Ikeda2023}.

A central question is whether the long-range order predicted by linear
theory survives nonlinearities. Indeed, nonlinear effects can
regenerate long-wavelength fluctuations and destabilize this
order~\cite{Schwartz1993,Nattermann1997,Maire2025,Kuroda2026}. So far,
our understanding of this issue has relied largely on perturbative
analyses and numerical simulations. The one-dimensional Kuramoto model
provides an ideal setting to address this question beyond perturbation
theory. For an open chain, the locked state can be obtained exactly
without linearizing the interaction~\cite{Dekker2013}, allowing us to
determine when long-range phase order survives nonlinearities and when
it breaks down.

In this Letter, we show that complete frequency locking and long-range
phase order can coexist at finite coupling in a one-dimensional Kuramoto
model with hyperuniform natural frequencies. We construct open chains of
independent $n$-site blocks with frequency spectrum $S_\omega(q)\sim
q^{2(n-1)}$ and obtain exact locked states for all $n\geq2$. Linear
theory predicts long-range phase order for all $n\geq3$, yet the exact
solutions exhibit this order only for odd $n$. We trace this even--odd
effect to a local reflection symmetry that prevents nonlinear phase
shifts from accumulating along the chain. Thus, hyperuniformity is
necessary but not sufficient: stronger suppression of long-wavelength
disorder alone does not guarantee order, whereas combining it with local
symmetry protects phase order below the conventional lower critical
dimension.

\emph{Model and scaling arguments}---We consider $N$ oscillators on a
$d$-dimensional hypercubic lattice of spacing $a$. Their phases obey
\begin{equation}
  \dot\theta_i=\omega_i+K\sum_{j\in\partial i}\sin(\theta_j-\theta_i),
  \label{eq:kuramoto}
\end{equation}
where $\partial i$ denotes the nearest neighbors of site $i$ and
$K>0$ is the coupling strength. We measure the quenched natural
frequencies $\omega_i$ relative to their sample mean and assume
that their spectral density satisfies
\begin{equation}
  S_\omega(\bq)=\frac{1}{N}\,
  \overline{\left|\sum_{j=1}^N\omega_j e^{\ii\bq\cdot\bx_j}\right|^2}
  \sim q^\alpha \quad(q\to0),
  \label{eq:frequency-spectrum}
\end{equation}
where $\bx_j$ is the position of site $j$, $q=|\bq|$, and the
overbar denotes a disorder average. Uncorrelated frequencies
correspond to $\alpha=0$, and hyperuniform frequencies to $\alpha>0$.

We first discuss frequency entrainment. Consider a block $B_\ell$ of
linear size $\ell$ in lattice units whose oscillators share a
time-averaged frequency
$\Omega$~\cite{Strogatz1988,Chowdhury2010,Mori2010}. Summing
Eq.~\eqref{eq:kuramoto} over the block cancels all internal
interactions. Each boundary bond carries a current of magnitude at most
$K$. Time averaging therefore gives
\begin{equation}
  \left|\sum_{i\in B_\ell}(\omega_i-\Omega)\right|
  \leq c_d K\ell^{d-1},
  \label{eq:block-bound}
\end{equation}
where $c_d$ is a geometric constant. For entrainment at the
mean frequency ($\Omega=0$), the root-mean-square frequency mismatch
in a randomly placed spherical block scales as~\cite{Torquato2018}
\begin{equation}
 \overline{\left(\sum_{i\in B_\ell}\omega_i\right)^2}^{1/2}
 \sim
 \begin{cases}
   \ell^{(d-\alpha)/2},          &0\leq\alpha<1,\\
   \ell^{(d-1)/2}\sqrt{\ln\ell}, &\alpha=1,\\
   \ell^{(d-1)/2},               &\alpha>1.
 \end{cases}
 \label{eq:block-fluctuations}
\end{equation}
For $\alpha<1$, the typical mismatch grows faster than the maximum
boundary current when $d<2-\alpha$. This comparison suggests
a lower critical dimension $d_{\mathrm{l}}^{\mathrm{F}}=2-\alpha$,
consistent with $d_{\mathrm{l}}^{\mathrm{F}}=2$ for uncorrelated
frequencies~\cite{Sakaguchi1987,Hong2005,Hong2007}.
For $\alpha>1$, the typical mismatch never grows faster than the
boundary current for $d\geq1$ (and remains bounded in $d=1$),
allowing entrainment at finite coupling.

Frequency entrainment, however, does not imply long-range phase order.
To examine phase order, we linearize Eq.~\eqref{eq:kuramoto} at strong
coupling and take the continuum limit~\cite{Hong2005},
\begin{equation}
  \partial_t\theta(\bx,t)=\omega(\bx)+D\nabla^2\theta(\bx,t),
  \qquad D=Ka^2.
  \label{eq:linear}
\end{equation}
The stationary phase spectrum is then
\begin{equation}
  S_\theta(\bq)=\frac{S_\omega(\bq)}{D^2q^4}\sim q^{\alpha-4}.
  \label{eq:phase-spectrum}
\end{equation}
The variance of the unwrapped phase about its spatial mean
is proportional to $\int d^dq\,S_\theta(\bq)$ and diverges in the
thermodynamic limit for $d+\alpha\leq4$ (logarithmically at
$d+\alpha=4$). Linear theory thus predicts
$d_{\mathrm{l}}^{\mathrm{P}}=4-\alpha$. In one dimension, these
arguments suggest that entrainment can occur without long-range phase
order for $1<\alpha\leq3$, whereas both are possible for $\alpha>3$.

\begin{figure}[t]
  \centering
  \includegraphics[width=0.93\columnwidth]{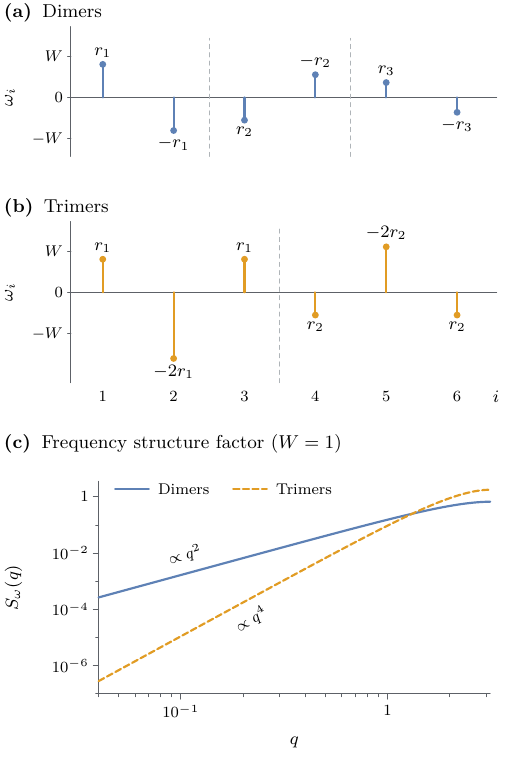}
  \caption{Hyperuniform natural frequencies for (a) dimers,
  $(r_m,-r_m)$, and (b) trimers, $(r_m,-2r_m,r_m)$. Dashed
  lines separate blocks with independent amplitudes $r_m$
  drawn uniformly from $[-W,W]$. (c) Disorder-averaged
  frequency spectra for $W=a=1$. At small $q$, $S_\omega(q)$
  vanishes as $q^2$ for dimers and $q^4$ for trimers.}
  \label{fig:frequencies}
\end{figure}

\emph{Random $n$-mer model}---To test these predictions, we consider a
one-dimensional chain with open boundaries. Even for identical
oscillators, a ring can support stable twisted states with a vanishing
global phase order parameter~\cite{Wiley2006,Kaiser2019}. Open
boundaries eliminate this complication and isolate the effect of
frequency correlations on long-range phase order.
Equation~\eqref{eq:kuramoto} becomes
\begin{equation}
  \dot\theta_i=\omega_i+J_{i-1}-J_i,
  \label{eq:kuramoto1}
\end{equation}
where $J_i=K\sin(\theta_i-\theta_{i+1})$ for $1\leq i<N$ and $J_0=J_N=0$.
To tune $\alpha$ using only short-range correlations, we divide the chain
into $M$ consecutive blocks of $n\geq2$ sites ($N=Mn$). Let
$\omega_{m,j}\equiv\omega_{n(m-1)+j}$ denote the frequency at site $j$
in block $m$. Adapting the construction of Ref.~\cite{Maire2025}, we set
\begin{equation}
  \omega_{m,j}=r_m v_j,\qquad
  v_j=(-1)^{j-1}\binom{n-1}{j-1},
  \label{eq:nmer}
\end{equation}
where $m=1,\ldots,M$, $j=1,\ldots,n$, and the $r_m$ are independent and
uniformly distributed on $[-W,W]$. We call this the random $n$-mer
model; its simplest examples are dimers ($n=2$) and trimers ($n=3$)
[Fig.~\ref{fig:frequencies}(a), (b)]. The binomial theorem and the
independence of $r_m$ give
\begin{align}
  S_\omega(q)
  =\frac{\overline{r_m^2}}{n}
    \left|\sum_{j=1}^n v_j e^{\ii qaj}\right|^2
  =\frac{W^2}{3n}\left[4\sin^2(qa/2)\right]^{n-1}.
  \label{eq:nmer-spectrum}
\end{align}
Hence $\alpha=2(n-1)$ [Fig.~\ref{fig:frequencies}(c)]. The block
argument allows entrainment for all $n\geq2$, whereas linear theory
predicts phase order only for $n\geq3$.

\emph{Numerical results}---Dimers ($\alpha=2$) and trimers ($\alpha=4$)
lie on opposite sides of the predicted threshold $\alpha=3$ for phase
order. We monitor frequency locking via the Edwards--Anderson
overlap~\cite{Hong2007,Chowdhury2010} and phase coherence via the phase
order parameter,
\begin{align}
  \EA(t,t_w)&=\left|\frac{1}{N}\sum_{j=1}^N
       e^{\ii[\theta_j(t_w+t)-\theta_j(t_w)]}\right|,
       \label{eq:overlap}\\
  R(t)&=\left|\frac{1}{N}\sum_{j=1}^N e^{\ii\theta_j(t)}\right|.
       \label{eq:phase-order}
\end{align}
In a fully locked state, all phases advance by the same amount over
time $t$, giving $\EA=1$ regardless of their relative phases.
Long-range phase order requires $R$ to remain nonzero as $N\to\infty$.

\begin{figure}[t]
  \centering
  \includegraphics[width=\columnwidth]{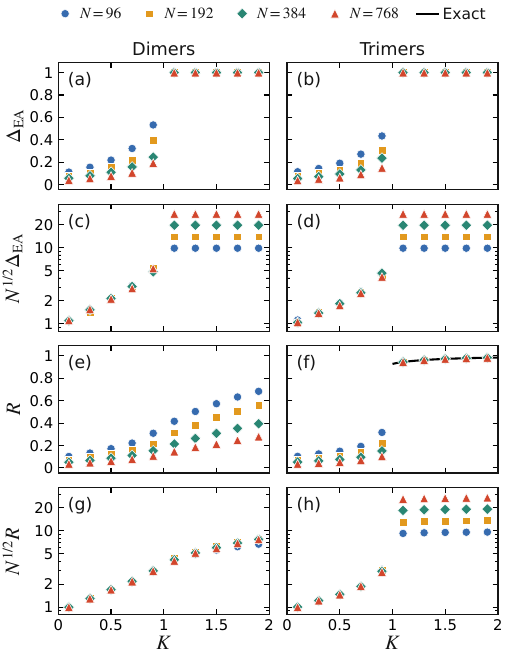}
  \caption{Frequency locking and phase order for dimers (left)
  and trimers (right) at $W=1$. (a), (b) Edwards--Anderson
  overlap $\EA$ and (c), (d) $N^{1/2}\EA$.
  (e), (f) Phase order parameter $R$ and (g), (h) $N^{1/2}R$.
  The rescaled quantities are plotted on logarithmic vertical
  axes. Symbols show averages over 256 realizations. The solid
  line in (f) gives the exact result for an infinite locked
  trimer chain, Eq.~\eqref{eq:trimer-order}.}
  \label{fig:dimers-trimers}
\end{figure}

We integrated Eq.~\eqref{eq:kuramoto1} from random initial phases for
$N=96$, $192$, $384$, and $768$ at $W=1$, using $t_w=t=2^{14}$ and
averaging over 256 independent realizations. Doubling both times left
the observed scaling unchanged. For trajectories satisfying a
sufficient condition for convergence to the locked state, we used the
exact asymptotic values (see End Matter).

Consistent with the block argument, both chains lock at finite coupling
[Fig.~\ref{fig:dimers-trimers}(a)--(d)]. For $K<1$, the approximate
collapse of $N^{1/2}\EA$ across system sizes indicates
$\EA\sim N^{-1/2}$. For $K>1$, $\EA$ reaches unity for all system sizes
studied, suggesting a common locking threshold $\Kc\approx 1$.

The two chains differ in the locked state, as predicted by linear
theory [Fig.~\ref{fig:dimers-trimers}(e)--(h)]. For $K<1$, $R$
decreases approximately as $N^{-1/2}$ in both chains. For $K>1$, this
scaling persists for dimers, with visible finite-size corrections at
strong coupling. For trimers, $R$ becomes nearly independent of $N$ and
agrees with the exact result in Eq.~\eqref{eq:trimer-order} [solid line
in Fig.~\ref{fig:dimers-trimers}(f)]. Thus, both chains lock, but only
trimers develop long-range phase order.

\begin{figure}[t]
  \centering
  \includegraphics[width=\columnwidth]{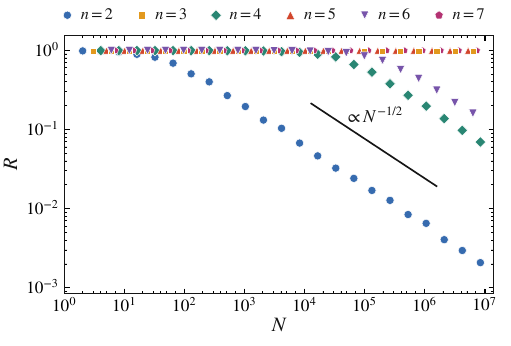}
  \caption{Phase order in locked $n$-mer chains at $K=1.5\Kc$,
  averaged over 256 realizations. As $N$ increases, $R$ approaches
  a nonzero limit for odd $n$ and decays as $N^{-1/2}$ for
  even $n$. The line has slope $-1/2$.}
  \label{fig:nmer}
\end{figure}

Does this agreement with linear theory persist for larger blocks? To
reach large $N$, we evaluated $R$ directly from the exact locked
solution derived below. Figure~\ref{fig:nmer} reveals an even--odd
effect for $n=2,\ldots,7$ at $K=1.5\Kc$, where $\Kc$ is the
thermodynamic locking threshold for each $n$: for odd $n$, $R$
approaches a nonzero limit, whereas for even $n$ it eventually decays
as $N^{-1/2}$.

\emph{Exact solution and local reflection symmetry}---To understand the
origin of the even--odd effect, we derive the exact locked states of the
random $n$-mer model. In an open chain, the block argument yields an
exact locking criterion. In a fully locked state, all oscillators rotate
at $\Omega=N^{-1}\sum_i\omega_i=0$. Summing Eq.~\eqref{eq:kuramoto1} over
the first $i<N$ sites gives
\begin{equation}
  K\sin(\theta_i-\theta_{i+1})=P_i,\qquad
  P_i\equiv\sum_{k=1}^i\omega_k.
  \label{eq:locked-bonds}
\end{equation}
A locked solution exists for
$K>\max_{1\leq i<N}|P_i|$~\cite{Strogatz1988,Dekker2013,Pando2024}, for
which Eq.~\eqref{eq:locked-bonds} can be inverted as
\begin{equation}
  \theta_{i+1}-\theta_i=-\arcsin(P_i/K).
  \label{eq:locked-increments}
\end{equation}
All bond stiffnesses $K\cos(\theta_i-\theta_{i+1})$ are positive, so
this solution is linearly stable up to a global phase shift.

At each block boundary, $P_{nm}=0$. Within block $m$, let
$P_{m,j}\equiv P_{n(m-1)+j}$. Pascal's identity gives
\begin{equation}
  P_{m,j}=r_m b_j,\qquad
  b_j=(-1)^{j-1}\binom{n-2}{j-1},
  \label{eq:block-currents}
\end{equation}
for $1\leq j<n$. Since $|r_m|\leq W$, the locking threshold in the
thermodynamic limit is
\begin{equation}
  \Kc=W\max_{1\leq j<n}|b_j|
  =W\binom{n-2}{\lfloor(n-2)/2\rfloor}.
  \label{eq:nmer-threshold}
\end{equation}
Thus $\Kc$ is finite for every fixed $n\geq2$. In particular, $\Kc=W$
for both dimers and trimers [Fig.~\ref{fig:dimers-trimers}(a), (b)].

The onset of complete locking can be understood by analogy with
one-dimensional percolation~\cite{Reynolds1977,Nishimori2011}. Each
block independently satisfies the locking condition
$\max_j|P_{m,j}|\leq K$ with probability $p=\min(K/\Kc,1)$. The
probability that a fully locked state exists is thus identical to the
spanning probability $p^{N/n}$, which jumps from zero to unity at $\Kc$
in the thermodynamic limit. For $K<\Kc$, we expect finite entrained
domains, analogous to finite clusters below the percolation threshold.
If their contributions to the overlap add incoherently at long times,
$\EA\sim N^{-1/2}$. For $K>\Kc$, the entire chain can lock, yielding
$\EA=1$. This picture is consistent with the apparent jump in $\EA$
observed for dimers and trimers
[Fig.~\ref{fig:dimers-trimers}(a)--(d)].

\begin{table}[t]
  \caption{Hyperuniformity exponent $\alpha$, locking threshold
  $\Kc/W$, and net phase shift $\Delta_m$ across block $m$
  for $n=2,\ldots,7$. Here $u_m=r_m/K$.}
  \label{tab:phase-shifts}
  \setlength{\tabcolsep}{3pt}
  \begin{ruledtabular}
  \begin{tabular}{cccc}
    $n$ & $\alpha$ & $\Kc/W$ & $\Delta_m$\\
    \hline
    2 &  2 &  1 & $-\arcsin u_m$\\
    3 &  4 &  1 & $0$\\
    4 &  6 &  2 & $-2\arcsin u_m+\arcsin(2u_m)$\\
    5 &  8 &  3 & $0$\\
    6 & 10 &  6 & $-2\arcsin u_m+2\arcsin(4u_m)-\arcsin(6u_m)$\\
    7 & 12 & 10 & $0$
  \end{tabular}
  \end{ruledtabular}
\end{table}

\begin{figure}[t]
  \centering
  \includegraphics[width=\columnwidth]{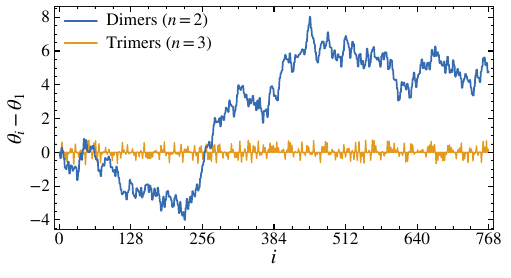}
  \caption{Unwrapped phases on the first 768 sites of two locked chains
  at $K=1.5\Kc$. In the dimer chain, the phase performs a random walk
  from block to block. In the trimer chain, the phase returns to
  $\theta_1$ at the end of each block, preventing phase diffusion along
  the chain.}
  \label{fig:phase-profiles}
\end{figure}

We now examine whether the locked state exhibits long-range phase
order. Since $P_{nm}=0$, the phase difference across each block
boundary vanishes. The accumulation of phase differences along the
chain is therefore governed by the net phase shift across each block,
\begin{equation}
  \Delta_m\equiv\theta_{nm}-\theta_{n(m-1)+1}
  =-\sum_{j=1}^{n-1}\arcsin(P_{m,j}/K).
  \label{eq:block-phase-shift}
\end{equation}
As Table~\ref{tab:phase-shifts} shows, $\Delta_m=0$ for odd $n$, so all
block endpoints share a common phase $\Phi$. For even $n$, $\Delta_m$
is generically nonzero. The shifts of successive blocks are independent
and symmetrically distributed, so the unwrapped phase performs a random
walk from block to block, as seen for dimers in
Fig.~\ref{fig:phase-profiles}. Phase correlations then decay
exponentially with distance, giving $\overline{R}=O(N^{-1/2})$ at fixed
$K>\Kc$.

Linearizing Eq.~\eqref{eq:block-phase-shift} gives
$\Delta_m^{\mathrm{lin}}=-(r_m/K)\sum_{j=1}^{n-1}b_j=0$ for all
$n\geq3$, predicting long-range phase order. However, this prediction
breaks down for every even $n\geq4$, where random nonlinear phase
shifts accumulate and destroy the order.

Why does the cancellation survive for odd $n$?
Equation~\eqref{eq:nmer} gives
$\omega_{m,n+1-j}=(-1)^{n-1}\omega_{m,j}$, so the frequencies are
reflection symmetric about the block center for odd $n$. For \emph{any}
reflection-symmetric block whose frequencies sum to zero, the currents
on reflected bonds are equal and opposite,
\begin{equation}
  P_{m,n-j}=-\sum_{k=n-j+1}^n\omega_{m,k}
           =-\sum_{k=1}^j\omega_{m,k}=-P_{m,j}.
  \label{eq:reflection}
\end{equation}
Since $\arcsin$ is odd, replacing $j$ by $n-j$ in
Eq.~\eqref{eq:block-phase-shift} gives $\Delta_m=-\Delta_m$. Local
reflection symmetry thus enforces $\Delta_m=0$ even in the nonlinear
model, preserving long-range phase order [Fig.~\ref{fig:nmer}].

Finally, we calculate the exact order parameter for trimers and compare
it with the numerical result. The phases in block $m$ are
$(\Phi,\Phi-\delta_m,\Phi)$ with $\delta_m=\arcsin(r_m/K)$. Since
$\overline{\sin\delta_m}=0$, the thermodynamic order parameter is
$R_\infty=(2+\overline{\cos\delta_m})/3$. Setting $x=W/K$ and averaging
over $r_m$ gives
\begin{equation}
  R_\infty=\frac23+\frac16\left(\sqrt{1-x^2}
                       +\frac{\arcsin x}{x}\right).
  \label{eq:trimer-order}
\end{equation}
This result agrees with Fig.~\ref{fig:dimers-trimers}(f). As
$K\downarrow W$, $R_\infty\to2/3+\pi/12\simeq0.928$. This finite limit
and the observed $N^{-1/2}$ decay below $\Kc$ suggest a discontinuous
onset of long-range phase order at the locking threshold.

\emph{Summary and outlook}---We have shown that hyperuniform natural
frequencies can stabilize both complete frequency locking and long-range
phase order in a one-dimensional Kuramoto chain with nearest-neighbor
coupling. In our random $n$-mer model, the bounded cumulative frequency
mismatch allows complete locking at finite coupling for all $n\geq2$,
whereas long-range phase order survives only for odd $n$. For even
$n\geq4$, nonlinear phase shifts accumulate randomly along the chain,
destroying the order predicted by linear theory. In contrast, for odd
$n$, local reflection symmetry cancels these shifts within each block,
preserving phase order. In the trimer chain, our exact solution and
simulations suggest a discontinuous onset of phase order at the locking
threshold.

Beyond the binomial family of Eq.~\eqref{eq:nmer}, local reflection
symmetry provides a general design principle for constructing natural
frequencies that preserve long-range phase order against nonlinearities.
Consider an open chain of independent, identically distributed blocks of
bounded size and amplitude, each with zero sum and reflection symmetry.
Relative to its center, each block's Fourier transform is an even
function of $q$ with no constant term and is therefore $O(q^2)$ as
$q\to0$, yielding $S_\omega(q)=O(q^4)$ ($\alpha\geq4$, exceeding the
linear threshold $\alpha=3$). Every such chain also enforces $\Delta_m=0$
and supports phase order at finite coupling regardless of block parity.
For example, the symmetric four-site block $(r_m,-r_m,-r_m,r_m)$ yields
$P_{m,1}=-P_{m,3}=r_m$ and $P_{m,2}=0$, giving $\Delta_m=0$ and
long-range phase order despite having a smaller exponent ($\alpha=4$)
than the binomial $n=4$ block ($\alpha=6$). Our results show that
sufficiently strong hyperuniformity is necessary for long-range phase
order in these models. Local reflection symmetry then protects this
order against nonlinearities by canceling phase shifts within each
block.

Engineering spatial correlations and local symmetry in the natural
frequencies provides a route to stabilizing long-range phase order below
the conventional lower critical dimension
($d_{\mathrm{l}}^{\mathrm{P}}=4$), without modifying the interaction
range or network topology. An important open question is how these
results extend to $d\geq2$. Higher-dimensional studies will clarify
whether $d_{\mathrm{l}}^{\mathrm{P}}=4-\alpha$ survives nonlinearities
and whether local symmetry plays a similar role. Recent advances in
experimental platforms with individually tunable natural
frequencies~\cite{Pando2024,Freitas2026} make experimental tests of
these predictions particularly promising.

\begin{acknowledgments}
This work was supported by JSPS KAKENHI Grant Numbers
JP23K13031 and JP25H01401.
\end{acknowledgments}

\section*{AI Use Disclosure}

The author used ChatGPT (OpenAI, 6.3 Astra) to assist with analytical
derivations, numerical implementation, data analysis, figure
preparation, literature searches, and manuscript drafting. The author
also used Gemini (Google, Neon) to verify the code generated with
ChatGPT and to refine the phrasing and clarity of the manuscript. The
author directed the analysis, independently verified the analytical and
numerical results, reviewed the manuscript, and takes full
responsibility for its scientific content.

\section*{Data Availability}

The data and simulation codes supporting the findings
of this study are available from the author upon
reasonable request.


\bibliography{reference}

\onecolumngrid
\clearpage

\section*{End Matter}
\twocolumngrid
\setcounter{equation}{0}
\renewcommand{\theequation}{A\arabic{equation}}
\renewcommand{\theHequation}{A\arabic{equation}}

\emph{Numerical methods}---For Fig.~\ref{fig:dimers-trimers}, we
integrated Eq.~\eqref{eq:kuramoto1} from random initial phases using
the fourth-order Runge--Kutta method with time step $h=1/8$ in units
where $W=1$. ChatGPT (OpenAI, 6.3 Astra) assisted in developing the
simulation and data analysis codes and performing numerical consistency
checks, and Gemini (Google, Neon) assisted in verifying the codes.

Slow relaxation toward the locked state poses a numerical challenge,
particularly in large systems. To overcome this difficulty, we derived
a sufficient condition for convergence to the stable locked state. Once
this condition was satisfied, we stopped the integration and evaluated
the asymptotic order parameters from the exact locked solution.

\emph{Convergence to the locked state}---Let
$\varphi_j=\theta_j-\theta_{j+1}$ ($1\leq j<N$) denote the phase
difference between neighboring oscillators, reduced to $(-\pi,\pi]$.
Summing Eq.~\eqref{eq:kuramoto1} over the first $j$ sites gives
\begin{equation}
  \sum_{i=1}^j\dot{\theta}_i
  =P_j-K\sin\varphi_j\equiv F_j,
\end{equation}
where $P_j=\sum_{i=1}^j\omega_i$. Since all oscillators are stationary
in the locked state, $F_j=0$ for every bond. We therefore use $F_j$ to
measure the deviation from the locked state.

Differentiating $F_j$ and using $\dot\theta_j=F_j-F_{j-1}$ gives
\begin{equation}
  \dot F_j=K\cos\varphi_j
  (F_{j-1}-2F_j+F_{j+1}),
  \label{eq:residual-diffusion}
\end{equation}
with $F_0=F_N=0$. This is a discrete diffusion equation with positive
diffusion coefficients as long as $|\varphi_j|<\pi/2$ for all bonds.

We now show that convergence to the locked state is guaranteed if, at
some time, all bonds satisfy
\begin{equation}
  |\varphi_j|<\frac{\pi}{2},\qquad
  |F_j|<K-\max_k|P_k|.
  \label{eq:criterion}
\end{equation}
Indeed, as long as the diffusion coefficients remain positive,
$\max_j|F_j|$ cannot increase. On the other hand, for any bond to reach
$|\varphi_j|=\pi/2$, $|F_j|$ must satisfy
\begin{equation}
  |F_j|\geq K-|P_j|\geq K-\max_k|P_k|,
\end{equation}
which is impossible once Eq.~\eqref{eq:criterion} holds. Thus, the
diffusion coefficients remain bounded away from zero, and $F_j$ decays
to zero on every bond.

\emph{Construction of the locked state}---Setting $F_j=0$ and choosing
the stable branch $|\varphi_j|<\pi/2$, we obtain
\begin{equation}
  \theta_{j+1}^*=\theta_j^*-\arcsin(P_j/K).
\end{equation}
Starting from $\theta_1^*=0$, we recursively determine all phases and
calculate
\begin{equation}
  R=\left|\frac{1}{N}\sum_{j=1}^N
  e^{\ii\theta_j^*}\right|.
\end{equation}
The Edwards--Anderson overlap in the locked state is $\EA=1$. For
trajectories satisfying Eq.~\eqref{eq:criterion}, we used these
asymptotic values; for all other trajectories, we measured the order
parameters directly from the numerical integration. For $K>W$, all
trajectories satisfied Eq.~\eqref{eq:criterion} by $t=12\,504<t_w$.
Thus, above the threshold, convergence was established before the
observation window, even when full relaxation was much slower.

For Figs.~\ref{fig:nmer} and~\ref{fig:phase-profiles}, we constructed
the locked states directly using the same recursion, without
integrating the equations of motion.

\end{document}